\documentclass[aps,prl,twocolumn,reprint,floatfix,superscriptaddress,nofootinbib,longbibliography,amsmath,amssymb]{revtex4-2}
\usepackage{graphicx,bm}
\usepackage[dvipsnames]{xcolor}
\definecolor{linkblue}{RGB}{26,70,116}
\usepackage[colorlinks=true,allcolors=linkblue]{hyperref}

\newcommand{\prlsection}[1]{\par\emph{#1.}\space\ignorespaces}

\newcommand{\ket}[1]{\lvert #1\rangle}
\newcommand{\bra}[1]{\langle #1\rvert}
\newcommand{\up}{\uparrow}
\newcommand{\dn}{\downarrow}
\newcommand{\ve}{\bm e}
\newcommand{\cdag}[1]{c^\dagger_{#1}}
\newcommand{\sdg}[1]{s^\dagger_{#1}}
\newcommand{\SSdot}{\mathbf S_i\cdot\mathbf S_j}

\hypersetup{
  pdfauthor={Taige Wang},
  pdftitle={Cooling the doped Hubbard model with fermionic tensor networks}
}

\begin{document}
\title{Cooling the doped Hubbard model with fermionic tensor networks}
\author{Taige Wang}
\email{taige\_wang@fas.harvard.edu}
\affiliation{Department of Physics, Harvard University, Cambridge, MA 02138, USA}
\affiliation{Materials Research Laboratory, Massachusetts Institute of Technology, Cambridge, MA 02139, USA}
\date{\today}

\begin{abstract}
The two-dimensional Hubbard model captures competing antiferromagnetism, stripe order, and $d$-wave pairing in doped Mott insulators, and is now realized in cold-atom quantum gas microscopes down to cryogenic temperatures where the fermion sign problem blocks determinant quantum Monte Carlo (DQMC). Here we combine imaginary-time evolution of fermionic projected entangled-pair states (fPEPS) with single-layer Monte Carlo sampling to reach $32\times32$ ground states and two-dimensional minimally entangled typical thermal states (METTS) down to $T/t=1/16$. At $U/t=8$ and $1/8$ hole doping without diagonal hopping, the ground state forms filled antiphase stripes across which $d$-wave pair correlations peak locally and decay to zero within one stripe period. At finite temperature, fPEPS METTS closely tracks unconstrained DQMC above the sign barrier and cools smoothly into the low-temperature regime, showing that free-trial constrained-path auxiliary-field QMC (CP-AFQMC) underestimates $(\pi,\pi)$ spin correlations beyond nearest neighbors, echoing cold-atom observations. Under hole doping, short-range antiferromagnetic correlations and local $d$-wave pair correlations develop largely by $T/t=1/4$, whereas short-range spin-charge correlations grow below $T/t=1/4$ without extended stripe order down to $T/t=1/16$.
\end{abstract}
\maketitle
\raggedbottom

\prlsection{Introduction}
The repulsive Hubbard model was introduced for narrow-band transition metals~\cite{hubbard1963,gutzwiller1963,kanamori1963}, solved in one dimension~\cite{liebwu1968}, and established after the discovery of cuprate superconductivity~\cite{bednorz1986} as the minimal model of correlated electrons in the $\mathrm{CuO}_2$ planes~\cite{anderson1987,zhangrice1988,dagotto1994,lee2006,scalapino2012,keimer2015}. At half filling, strong onsite repulsion $U$ produces a Mott-insulating N\'eel antiferromagnet~\cite{hirsch1985,white1989,dagotto1994,qin2022}. Doping holes frustrates staggered spin order, producing pseudogap and strange-metal regimes at finite temperature and competing stripe and $d$-wave superconducting ground states separated by less than $10^{-2}t$ per site~\cite{zaanen1989,poilblanc1989,machida1989,schulz1990,tranquada1995,kivelson1998,fradkin2015,huang2019,arovas,qin2022}. At zero temperature, benchmarks across cluster embeddings~\cite{georges1996,maier2005,knizia2012,gull2013,zheng2016,mai2022}, variational Monte Carlo (VMC)~\cite{gros1988,sorella2002,tocchio2016,ido2018,sorella2023}, auxiliary-field QMC (AFQMC)~\cite{white1989,zhang1997,qin2016}, and tensor networks~\cite{white1998,corboz2014,corboz2016,leblanc} show that near $U/t=8$ and hole doping $\delta=1/8$, vanishing diagonal hopping $t'=0$ yields filled period-eight stripes without long-range superconductivity~\cite{zheng,ponsioen2019,qin2020}, whereas finite $t'$ stabilizes partially filled superconducting stripes~\cite{jiang2019,chung2020,xu2024}. At finite temperature, by contrast, how the doped Mott state cools toward these competing spin, charge, and pairing regimes in two dimensions remains open~\cite{huang2017,wietek2021,xiao2023,simkovic2024}.

Finite-temperature benchmarks have become critical for cold-atom quantum gas microscopes, which realize the two-dimensional Hubbard model with single-site spin and charge resolution~\cite{jordens2008,schneider2008,esslinger2010,greif2013,hart2015,gross2017,chalopin2025} and image antiferromagnetism, transport, strings, polarons, and pairing correlations~\cite{parsons2016,boll2016,cheuk2016,mazurenko2017,brown2019,nichols2019,chiu2019,koepsell2019,koepsell2021,bohrdt2021,sompet2022,hirthe2023,hartke2023,bourgund2025,blatz2025,chalopin2026}. Lacking an external bath, experiments determine temperature by matching local observables to theory~\cite{paiva2010,hart2015,mazurenko2017,hartke2020}, where determinant QMC (DQMC) is exact under doping only down to the $T/t\approx1/4$ sign-problem barrier~\cite{blankenbecler1981,white1989,loh1990,troyer2005,alf}. Cryogenic microscopes now cool half-filled gases to $T/t\approx0.05$ and doped gases to $T/t\sim0.1$~\cite{xu2025,kendrick2026}. There, doped experiments find $(\pi,\pi)$ spin correlations beyond nearest neighbors above constrained-path AFQMC (CP-AFQMC) curves while seeing at most weak stripe correlations~\cite{xu2025,currie2025,chalopin2026}.

\begin{figure*}[t]
\centering
\includegraphics[width=.98\textwidth]{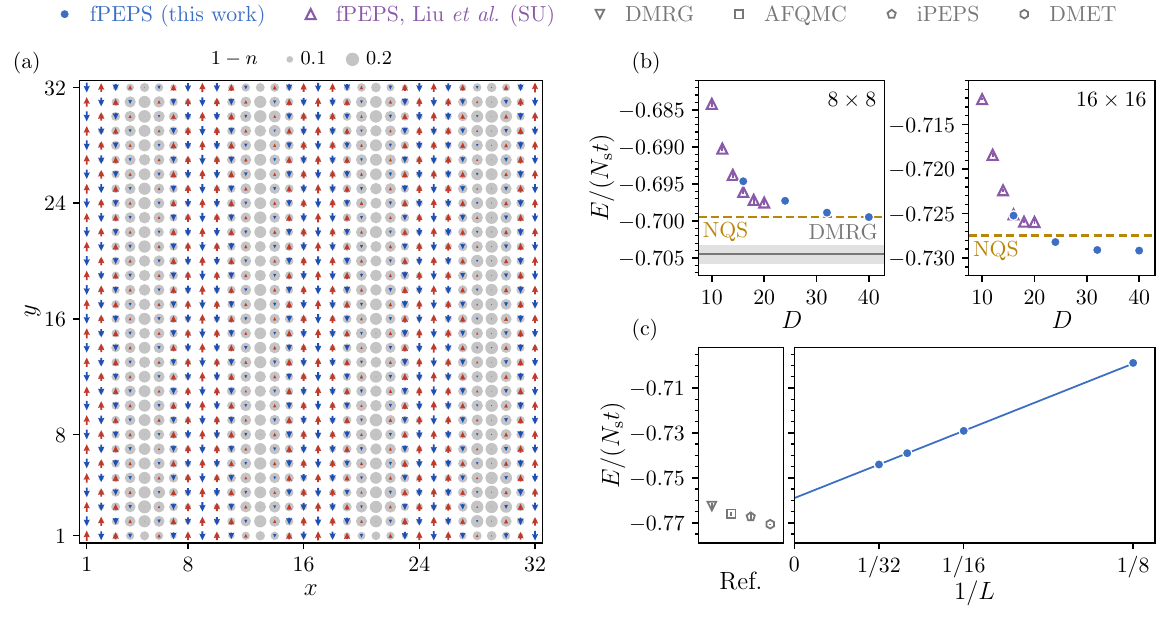}
\caption{\label{fig:gs}
Ground-state convergence and bulk antiphase stripes on $L\times L$ open squares at hole doping $\delta=1/8$ and $U/t=8$.
(a) Real-space hole and spin texture across two $\lambda_{\mathrm{s}}=16$ spin periods on $32\times32$ sites from fPEPS at bond dimension $D=32$ and boundary-MPS bond dimension $\chi=64$, with disk diameter proportional to $1-\langle n_i\rangle$ and arrows showing $\langle S_i^z\rangle$.
(b) Energy per site $E/(N_{\mathrm{s}}t)$ on $N_{\mathrm{s}}=L^2$ sites versus $D$ at $\chi\geq 3D$ compared with simple-update (SU) fPEPS~\cite{liu}, Transformer neural quantum states (NQS) on the same open squares~\cite{gu}, and extrapolated $8\times8$ DMRG~\cite{liu}.
(c) Open-boundary $1/L$ scaling of $E/(N_{\mathrm{s}}t)$ at $D=32$ and $\chi=96$ with a linear fit through $L=16$ and $32$ tested at $L=24$, compared with bulk DMRG, AFQMC, infinite PEPS (iPEPS), and density-matrix embedding (DMET) references~\cite{zheng2016,corboz2016,qin2016,zheng}.}
\end{figure*}

Reaching this regime numerically faces two bottlenecks. First, filled antiphase stripes at $\delta=1/8$ have charge period $\lambda_{\mathrm{c}}=8$ and spin period $\lambda_{\mathrm{s}}=16$, so a $16\times16$ lattice holds only one spin period. Ground-state density-matrix renormalization group (DMRG) is restricted to cylinders of width four to eight~\cite{white1998,zheng,jiang2019,qin2020,xu2024}, while two-dimensional neural quantum states (NQS)~\cite{carleo2017,luo2019,moreno2022,roth2025,gu} and fermionic projected entangled-pair states (fPEPS)~\cite{verstraete,verstraete2008,barthel,kraus,corboz,cirac2021,liu,dai} had stopped at $16\times16$ sites prior to concurrent $32\times32$ neural-Gaussian and variational-projector studies~\cite{chen,chi2026,shi2026}. Second, at finite temperature, quasi-one-dimensional matrix-product methods remain restricted to narrow cylinders, including cylinder implementations of minimally entangled typical thermal states (METTS)~\cite{white,stoudenmire,wietek2021}, exponential tensor renormalization group (XTRG)~\cite{chen2018,zhangvondelft2025}, and tangent-space TRG (tanTRG)~\cite{li2023,li2025mpo}. Directly in two dimensions, diagrammatic Monte Carlo (DiagMC) requires high-order series resummation in the thermodynamic limit~\cite{rossi2017,simkovic2020,simkovic2024,currie2025} and CP-AFQMC carries a low-temperature trial-state bias~\cite{zhang1999,he,xiao2023,safire}. Thermal infinite PEPS (iPEPS) reaches $T/t=1/8$ under doping~\cite{sinha2022,sinha2025}, whereas finite-cluster thermal PEPS has stopped at half-filled $6\times6$ lattices due to the cost of bilayer contractions~\cite{czarnik2019,czarnik2019vtnr,sinha2024} or full density-operator representations~\cite{zhang2025pepo}.

Here we overcome both bottlenecks by combining imaginary-time evolution of two-dimensional fPEPS with single-layer Monte Carlo sampling. We resolve two $\lambda_{\mathrm{s}}=16$ spin periods on $32\times32$ ground states, and cool two-dimensional fPEPS METTS on $8\times8$ squares from the high-temperature DQMC regime down to $T/t=1/16$, with finite-$D$ diagnostics to $1/32$, benchmarking CP-AFQMC and tracking how local pairing and stripe correlations emerge.

\prlsection{Single-layer fPEPS and sampled METTS}
We study the square-lattice Hubbard Hamiltonian with nearest-neighbor hopping $t$ and zero diagonal hopping $t'=0$~\cite{hubbard1963},
\begin{equation}
 H=-t\sum_{\langle ij\rangle,\sigma}
 \bigl(\cdag{i\sigma}c_{j\sigma}+\mathrm{H.c.}\bigr)
 +U\sum_i n_{i\up}n_{i\dn},
 \label{eq:H}
\end{equation}
where $\cdag{i\sigma}$ creates a spin-$\sigma\in\{\up,\dn\}$ electron at $\mathbf r_i=(x_i,y_i)\in\{1,\ldots,L\}^2$ on an $L\times L$ open square of $N_{\mathrm{s}}=L^2$ sites, $n_{i\sigma}=\cdag{i\sigma}c_{i\sigma}$, and $n_i=n_{i\up}+n_{i\dn}$. At $U/t=8$ and hole doping $\delta=1-N/N_{\mathrm{s}}$ for $N=\langle\hat N\rangle$ and $\hat N=\sum_i n_i$, we represent pure states $\ket{\psi}$ by parity-even site tensors of bond dimension $D$ evolved via symmetric second-order Trotter simple update~\cite{jiang,corboz,dai,liu2021} at step $\tau t=0.01$ for ground states and $\tau t=0.05$ for thermal states. Projecting onto Fock state $\ket{n}$ gives a single-layer network $\langle n\vert\psi\rangle$ of bond dimension $D$, contracted via boundary matrix product states (MPS) of bond dimension $\chi$ to sample $|\langle n\vert\psi\rangle|^2$~\cite{verstraete,lubasch2014njp,lubasch2014prb,sandvik,schuch,wang2011,liu2017,liu2021,wudai2026}.

Reaching $D=40$ with low-variance correlations relies on three advances. First, linear Jordan--Wigner mappings normally leave configuration-dependent swap-gate signs across distant virtual bonds~\cite{dai,wudai2026}. Ordering sites along an alternating zigzag column path absorbs all virtual-leg crossing signs once into fixed single-site masks, reducing $\langle n\vert\psi\rangle$ to a static bosonic network times a scalar Fock sign. Second, labeling the $D$ virtual states directly by conserved charge or spin quantum numbers~\cite{singh2010,singh2011} avoids sector zero-padding~\cite{du2026gpu}, while forming only the $\chi\times\chi$ Cholesky-QR Gram matrix in double precision during single-precision GPU compression prevents condition-number squaring from erasing small singular weights. Third, blurred one-hop proposals~\cite{wan} suppress nodal energy variance, and conditioning off-diagonal spin and pair transfers on small Fock subspaces keeps estimators within $[-1,1]$~\cite{ferris}. Together, these prepare a $16\times16$, $D=32$ ground state and measure its energy in $5.2$ H200 GPU-hours total, and generate a $200$-state $8\times8$ thermal chain in $17$ H200 GPU-hours.

At finite temperature $T=1/\beta$, METTS~\cite{white,stoudenmire,hendry2022} evolves orthonormal product states $\ket{a}$ without pinning fields into pure thermal states
\begin{equation}
 \ket{\phi_a}=\frac{e^{-\beta H/2}\ket{a}}
 {\sqrt{\bra{a}e^{-\beta H}\ket{a}}},
 \label{eq:metts}
\end{equation}
and collapses $\ket{\phi_a}$ onto seed $\ket{b}$ with probability $|\langle b\vert\phi_a\rangle|^2$ to sample the Gibbs trace. Keeping $\ket{\phi_a}$ in four-dimensional Fock space avoids bilayer $D^2$ scaling and $16$-dimensional density-operator bases, reaching $D=24$ on $8\times8$ squares using charge-$U(1)$ tensors at fixed $N$ and $\mathbb{Z}_2$-parity tensors grand canonically. At fixed $N$, alternating $z$-occupation collapse with onsite rotations of singly occupied sites into $S_i^x$ eigenstates for $\mathbf S_i=(S_i^x,S_i^y,S_i^z)$ mixes all $S_{\mathrm{tot}}^z=\sum_i S_i^z$ sectors at fixed $D$~\cite{stoudenmire,bruognolo2015,binder2017,wietek2021}, and measuring all three components of $\langle\SSdot\rangle$ restores spin-rotation symmetry. Under $H-\mu\hat N$, onsite rotations mixing $\ket{0}$ with $\ket{\up\dn}$ preserve total parity $(-1)^{\hat N}$, whereas multi-site parity flips~\cite{bruognolo2015,binder2017,sinha2024} break local parity invariance. Attaching a $\mathbb{Z}_2$ parity ancilla to one corner tensor couples even- and odd-$N$ sectors within a parity-even network, and because single-corner flips switch parity more slowly than bulk flips, we combine even- and odd-initialized chains at $T/t\geq1/4$ via step-by-step parity transition rates~\cite{bennett1976,binder2017}.

\begin{figure}[t]
\centering
\includegraphics[width=\columnwidth]{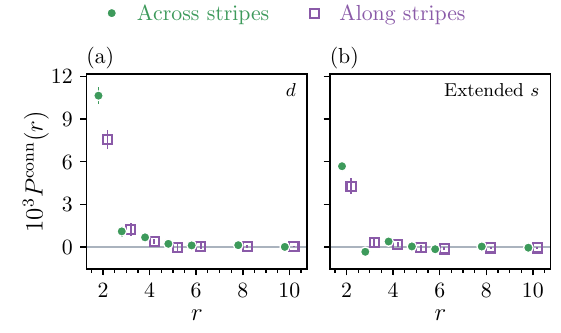}
\caption{\label{fig:pair}
Connected (a) $d$-wave and (b) extended-$s$ pair correlations $10^3 P^{\mathrm{conn}}(r)$ versus separation $r$ on the $16\times16$ striped ground state at $U/t=8$ and $\delta=1/8$ for bond dimension $D=32$ and boundary-MPS bond dimension $\chi=96$, placing one pair center on a hole-rich column and displacing the other across or along the stripes.}
\end{figure}

\prlsection{Filled stripes and short-range pairing}
At $\delta=1/8$, a $16\times16$ square holds only one $\lambda_{\mathrm{s}}=16$ spin period, while simple-update fPEPS previously stopped at $D=20$~\cite{liu}, roughly $3\times10^{-3}t$ per site above energy convergence. In Fig.~\ref{fig:gs}(b), enforcing $U(1)_\up\times U(1)_\dn$ symmetry gives a slightly higher $8\times8$ simple-update energy at $D=16$ than charge-only $U(1)$ tensors~\cite{liu}, which allow transverse spin canting before sampling at $S_{\mathrm{tot}}^z=0$. Rotating our $D=16$ state by $\pi/2$ in spin space before $S_{\mathrm{tot}}^z=0$ sampling recovers the charge-only energy of Ref.~\cite{liu} on $8\times8$ sites, whereas the same projection on $16\times16$ sites yields no gain within statistical uncertainty, consistent with $O(1/L^2)$ scaling, and sparser $U(1)_\up\times U(1)_\dn$ blocks let us reach $D=32$ and $40$. After relaxing stripe-pinned seeds under $H$, raising $D$ from $24$ to $32$ and $40$ lowers the $16\times16$ energy by $8.9\times10^{-4}t$ and $7\times10^{-5}t$ per site, converging in $D$ to within $10^{-4}t$ without gradient optimization. At $D=40$, our $8\times8$ energy matches Transformer NQS~\cite{gu}, and our $16\times16$ energy $-0.72917(25)t$ lies $1.70\times10^{-3}t$ below Transformer NQS on the same open square~\cite{gu}. In Fig.~\ref{fig:gs}(c) at fixed $D=32$ and $\chi=96$, the open-boundary $1/L$ line through $L=16$ and $32$ passes through $L=24$ and extrapolates to $-0.7590(4)t$, within the $\sim5\times10^{-3}t$ simple-update offset above bulk DMRG, AFQMC, iPEPS, and DMET benchmarks~\cite{zheng2016,corboz2016,qin2016,zheng}.

On $32\times32$ sites in Fig.~\ref{fig:gs}(a), two full spin periods place interior domain walls well away from the open boundaries. Holes concentrate onto four site-centered walls of charge period $\lambda_{\mathrm{c}}=8$ at over twice the domain hole density, while $(-1)^{x_i+y_i}\langle S_i^z\rangle$ flips sign across each wall with spin period $\lambda_{\mathrm{s}}=16$. Site-centered seeds relax $4.0(3)\times10^{-3}t$ per site below bond-centered seeds on $16\times16$ sites at $D=32$, stabilizing filled walls that suppress long-range pairing at $t'=0$~\cite{kivelson1998,corboz2014,fradkin2015,qin2020,xu2024}. Using nearest-neighbor singlets $\sdg{ij}=(\cdag{i\up}\cdag{j\dn}-\cdag{i\dn}\cdag{j\up})/\sqrt2$ and $\Delta^\dagger_\alpha(i)=\frac12\sum_{\ve} f_\alpha(\ve)\sdg{i,i+\ve}$ over unit vectors $\ve\in\{\pm\hat{\mathbf x},\pm\hat{\mathbf y}\}$ for $\alpha\in\{s,d\}$ with $f_s(\ve)=1$ and $f_d(\pm\hat{\mathbf x})=-f_d(\pm\hat{\mathbf y})=1$, we measure
\begin{equation}
 P_\alpha^{\mathrm{conn}}(i,j)=
 \mathrm{Re}\langle\Delta^\dagger_\alpha(i)\Delta_\alpha(j)\rangle
 - P_\alpha^{\mathrm{disc}}(i,j),
 \label{eq:pair}
\end{equation}
where $P_\alpha^{\mathrm{disc}}(i,j)$ subtracts the single-particle Wick contraction formed from ensemble-averaged $\langle\cdag{i\sigma}c_{k\sigma}\rangle$.

Fig.~\ref{fig:pair} plots $P_\alpha^{\mathrm{conn}}(r)$ versus separation $r=|\mathbf r_i-\mathbf r_j|$ on the $16\times16$, $D=32$ ground state. At $r=2$, $10^3 P_d^{\mathrm{conn}}(r)$ in Fig.~\ref{fig:pair}(a) reaches $10.63(58)$ across walls and $7.56(64)$ along them, nearly double the extended-$s$ values in Fig.~\ref{fig:pair}(b). Extended-$s$ correlations drop to zero for $r\geq 3$, whereas $d$-wave correlations remain finite at $r=3$ and $4$ and decay by one stripe period $r=8$ to $0.131(128)$ across stripes and $0.051(88)$ along them. Keeping only bond pairs on four distinct sites, $P_d^{\mathrm{conn}}(r)$ still decreases from $r=2$ to $r=8$ by $3.21(49)\times 10^{-3}$ across stripes and $2.54(42)\times 10^{-3}$ along them. Across $r=6,8,10$, both channels remain within $1.5$ standard errors of zero, showing no long-range pairing on the $16\times16$ stripe state at $t'=0$.

\begin{figure*}[t]
\centering
\includegraphics[width=.98\textwidth]{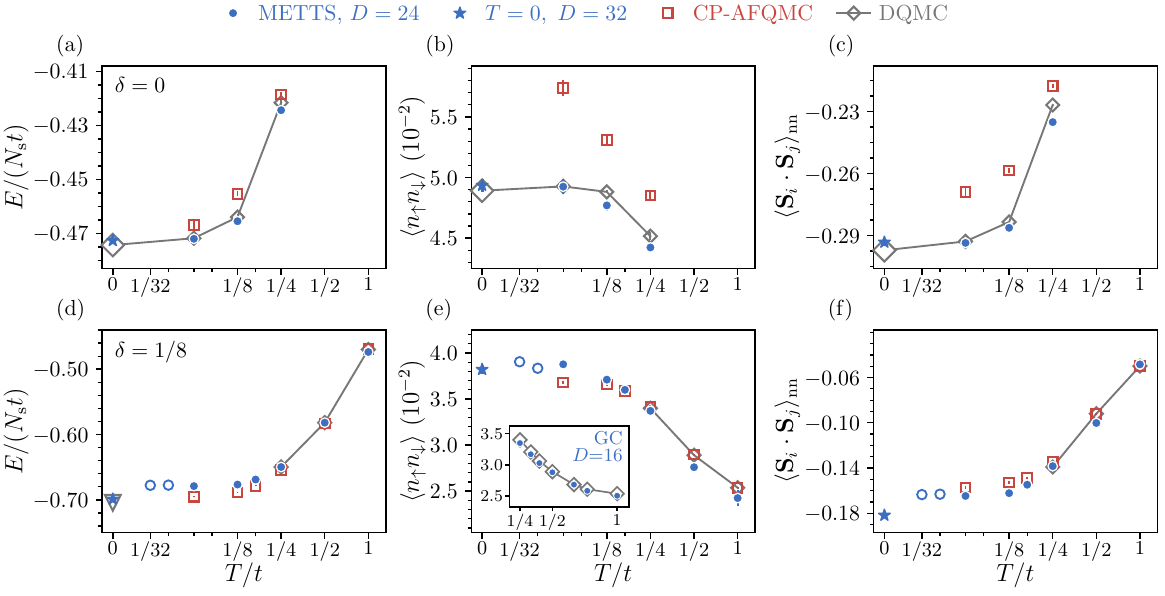}
\caption{\label{fig:thermal}
Finite-temperature benchmarks on an open $8\times8$ square at $U/t=8$ for canonical fPEPS METTS at bond dimension $D=24$, $\chi=72$, and $\tau t=0.05$ for (a)--(c) half filling $\delta=0$ with $N=64$ and (d)--(f) doping $\delta=1/8$ with $N=56$, compared with grand-canonical (GC) free-trial CP-AFQMC at $\Delta\tau t=0.02$~\cite{he,safire} and DQMC at $\Delta\tau t=0.025$~\cite{alf}. In (d), CP-AFQMC energies are shifted by $(\mu/t)(7/8-\langle n\rangle)$ to $n=7/8$. Open blue circles at $T/t=1/24,1/32$ mark finite-$D$ points above thermodynamic energy bounds, the inset in (e) compares GC $D=16$ METTS with DQMC at the same $(T,\mu)$, stars mark $D=32$ fPEPS ground states, $T=0$ diamonds in (a)--(c) mark $\Theta t=20$, $\Delta\tau\to0$ projective QMC~\cite{alf}, and the $T=0$ triangle in (d) marks extrapolated $8\times8$ DMRG at $-0.7045(13)t$~\cite{liu}.}
\end{figure*}

\begin{figure}[t]
\centering
\includegraphics[width=.96\columnwidth]{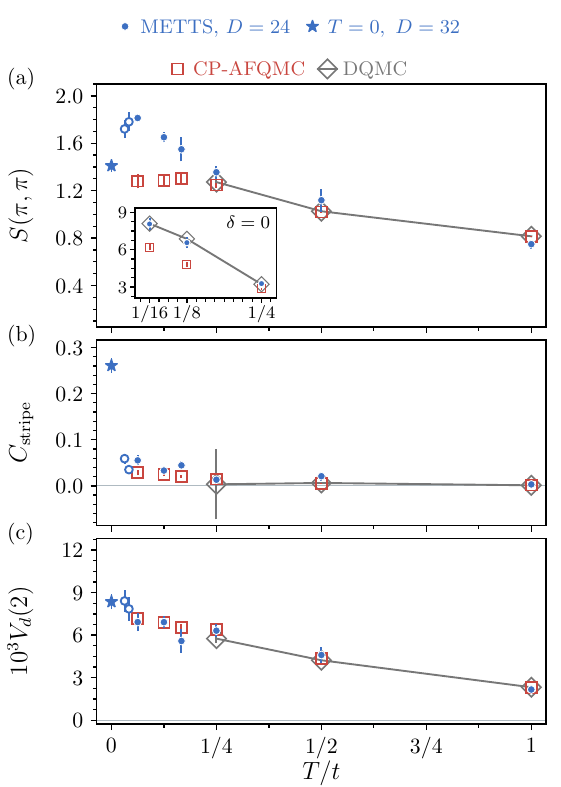}
\caption{\label{fig:correlations}
Cooling of spin, stripe, and local pairing correlations on an open $8\times8$ square at $U/t=8$ and $\delta=1/8$ from canonical $D=24$ fPEPS METTS. Shown on a linear $T/t$ axis are (a) antiferromagnetic peak $S(\pi,\pi)$, with a $\delta=0$ inset comparing METTS and CP-AFQMC against exact DQMC, (b) spin-charge stripe correlator $C_{\mathrm{stripe}}$, and (c) local $d$-wave pair correlation $V_d(2)\equiv P_d^{\mathrm{conn}}(2)$ at separation $r=2$, with open blue circles at $T/t=1/24,1/32$ and stars at the $D=32$ ground state.}
\end{figure}

\prlsection{Quantum-gas thermometry and constrained-path bias}
Microscopes infer temperature from double occupancy $\langle n_\up n_\dn\rangle$ and nearest-neighbor spin correlations $\langle\SSdot\rangle_{\mathrm{nn}}$~\cite{paiva2010,hart2015,mazurenko2017,xu2025}. Below $T/t\approx1/4$, unpinned QMC benchmarks use CP-AFQMC with a free-electron trial state~\cite{he,safire}, whereas doped cold-atom studies use self-consistent or tuned Hartree--Fock trials~\cite{xiao2023,xu2025}. In Figs.~\ref{fig:thermal}(a)--\ref{fig:thermal}(c) at half filling, $D=24$ METTS closely tracks unconstrained DQMC down to $T/t=1/16$, capturing the low-temperature upturn of $\langle n_\up n_\dn\rangle$ as it cools toward the $T=0$ projective QMC~\cite{alf} and $D=32$ fPEPS ground states, whereas free-trial CP-AFQMC overestimates energy and double occupancy below $T/t=1/4$ and underestimates $|\langle\SSdot\rangle_{\mathrm{nn}}|$. In the half-filled inset of Fig.~\ref{fig:correlations}(a), METTS yields $S(\pi,\pi)=8.06(48)$ at $T/t=1/16$ in agreement with DQMC at $8.093(4)$, whereas free-trial CP-AFQMC underestimates $S(\pi,\pi)$ by $30\%$ at $T/t=1/8$ and $23\%$ at $T/t=1/16$, with $95\%$ of the $T/t=1/8$ shortfall arising beyond nearest neighbors.

At $\delta=1/8$ in Figs.~\ref{fig:thermal}(d)--\ref{fig:thermal}(f), canonical $N=56$ METTS lies slightly below grand-canonical DQMC in $\langle n_\up n_\dn\rangle$ for $T/t\gtrsim1/2$ in Fig.~\ref{fig:thermal}(e) due to the $O(T/L^2)$ number-fluctuation shift and ten-sweep inner Markov chains. Matching $(T,\mu)$ in grand-canonical METTS in the inset removes this offset across all seven temperatures down to $T/t=1/4$ at $D=16$, reproduces $T/t=1/4$ spin correlations to distance $\sqrt{5}$ at $D=24$, and reduces $D=24$ deviations in $w=\langle H-\mu\hat N\rangle/(64t)$ fivefold relative to free-trial CP-AFQMC at $T/t=1/3$ and $1/4$. Below $T/t=1/4$, this $O(T/L^2)$ ensemble difference shrinks while the sign problem prevents DQMC from calibrating $\mu(T)$. Canonical $D=24$ METTS fixes $N=56$ without paired parity chains or density drift and cools smoothly down to $T/t=1/16$, whereas $T/t=1/24$ and $1/32$ level off slightly above finite-volume thermodynamic energy bounds derived from $T/t=1/3$ DQMC and the $D=32$ ground state. Fixed-$\mu$ CP-AFQMC instead drifts to $n\approx0.861$, and its shifted energy in Fig.~\ref{fig:thermal}(d) drops spuriously below DQMC and METTS while underestimating $\langle n_\up n_\dn\rangle$ and $|\langle\SSdot\rangle_{\mathrm{nn}}|$.

\prlsection{Stripe correlations and local pairing upon cooling}
To track how antiferromagnetic spin correlations develop upon cooling under doping~\cite{tranquada1995,huang2017,wietek2021,xiao2023,bourgund2025}, we evaluate the spin structure factor at wave vector $\mathbf q$,
\begin{equation}
 S(\mathbf q)=\frac{1}{N_{\mathrm{s}}}\sum_{ij}
 e^{i\mathbf q\cdot(\mathbf r_i-\mathbf r_j)}
 \langle\SSdot\rangle.
 \label{eq:Sq}
\end{equation}
On the linear temperature axis of Fig.~\ref{fig:correlations}(a), $D=24$ METTS tracks exact DQMC down to $T/t=1/4$ and rises steeply at lower temperatures to $S(\pi,\pi)=1.81(3)$ at $T/t=1/16$, exceeding $1.41(5)$ in the $D=32$ striped ground state, whereas free-trial CP-AFQMC levels off below the ground-state value for $T/t\leq1/4$. Starting the thermal chain from an antiphase stripe likewise gives $1.81(13)$, showing that preformed domain walls melt to the same $(\pi,\pi)$ peak, and $S(\mathbf q)$ peaks at $(\pi,\pi)$ throughout. On an unpinned $8\times8$ box, two-point $S(\mathbf q)$ cannot resolve weak stripes because averaging over wall positions and four axial satellite directions around $(\pi,\pi)$ washes out peak splitting on the $2\pi/8$ grid. Cold-atom studies have previously probed stripes using tunneling anisotropy~\cite{bourgund2025}, distant spin sign reversals~\cite{xu2025}, or local hole-spin-spin correlators that are already nonzero for isolated polarons at $T/t\sim1$~\cite{koepsell2019,huang2023,bourgund2025,chalopin2026}.

To detect unpinned stripes without four-direction dilution, we introduce a global translation- and $C_4$-invariant spin-charge correlator built from the cubic Landau coupling $\mathrm{Re}[\rho_a(2q)\mathbf M_a(-q)\cdot\mathbf M_a(-q)]$~\cite{zachar} between staggered spin $\mathbf M_a(q)=\sum_i\eta_i\mathbf S_i e^{iqa_i}$ at $q=\pi/8$ and hole density $\rho_a(2q)=\sum_k(1-n_k)e^{2iqa_k}$ along $a\in\{x,y\}$ with $\eta_i=(-1)^{x_i+y_i}$. Removing onsite terms and subtracting a uniform hole background across the remaining $N_{\mathrm{s}}-2$ sites for $N_{\mathrm{h}}=N_{\mathrm{s}}-N$ holes defines
\begin{align}
 C_{\mathrm{stripe}}&=-\frac{1}{2N_{\mathrm{s}}}\sum_{a=x,y}\sum_{i\neq j}\eta_i\eta_j
 \bigl\langle W^a_{ij}\,\mathbf S_i\cdot\mathbf S_j\bigr\rangle,\nonumber\\
 W^a_{ij}&=\frac{1}{N_{\mathrm{h}}}\sum_k(1-n_k)\cos\bigl[q(2a_k-a_i-a_j)\bigr]\nonumber\\
 &\quad+\frac{2}{N_{\mathrm{s}}-2}\cos\bigl[q(a_i-a_j)\bigr].
 \label{eq:B}
\end{align}
Because $2a_k-a_i-a_j$ locks hole positions to the spin-pair midpoint within each snapshot, wall translations cancel and horizontal and vertical stripes add positively, while uniform N\'eel order or in-phase charge waves cancel whenever $L$ spans integer spin periods and leave only a $\lesssim0.03$ open-boundary and polaronic baseline on the half-period $8\times8$ square, matching non-striped CP-AFQMC in Fig.~\ref{fig:correlations}(b). Upon cooling in METTS, $C_{\mathrm{stripe}}$ rises to $0.055(11)$ at $T/t=1/16$ compared with $0.261(15)$ at $T=0$, with short-range pairs at $r<4$ contributing $0.051(7)$ and pairs at $r\geq4$ only $0.005(6)$, versus $46\%$ from $r\geq4$ at $T=0$. Short-range spin-charge correlations thus strengthen below $T/t=1/4$ without resolved extended antiphase walls down to $T/t=1/16$, while $T/t=1/24$ and $1/32$ exceed the thermodynamic energy bounds and leave equilibrium behavior below $T/t=1/16$ open.

Fig.~\ref{fig:correlations}(c) shows that local $d$-wave pairing $V_d(2)\equiv P_d^{\mathrm{conn}}(2)$ develops well above stripe temperatures. Cooling from $T/t=1$ to $1/4$ triples $10^3 V_d(2)$ from $2.2(2)$ to $6.3(5)$ alongside $|\langle\SSdot\rangle_{\mathrm{nn}}|$ in Fig.~\ref{fig:thermal}(f), completing $67\%$ of its growth toward the ground state versus $4\%$ for $C_{\mathrm{stripe}}$. By $T/t=1/8$, $10^3 V_d(2)$ reaches $6.9(4)$ matching CP-AFQMC and the disjoint four-site contribution alone rises by $1.19(20)$ from $T/t=1$, showing that local $d$-wave pair correlations build up alongside short-range antiferromagnetism long before extended stripes form.

\prlsection{Discussion}
Together, our $32\times32$ ground-state and $8\times8$ thermal fPEPS results establish a clear cooling hierarchy at $\delta=1/8$. Short-range spin correlations and local $d$-wave pair correlations $V_d(2)$ develop largely by $T/t=1/4$, short-range spin-charge correlations strengthen below $T/t=1/4$, and extended stripe order sets in only below $T/t\approx1/16$~\cite{wietek2021,li2025mpo}, where filled walls at $t'=0$ confine pairing within one stripe period~\cite{zheng,jiang2019,qin2020,xu2024,chen}.

In cryogenic microscopes at $T/t\approx0.05$ to $0.1$~\cite{xu2025,kendrick2026}, doped spin correlations beyond nearest neighbors exceed self-consistent CP-AFQMC curves while showing at most weak stripe correlations, as also seen against thermodynamic-limit DiagMC~\cite{xu2025,currie2025,chalopin2026}. On finite clusters, fPEPS METTS likewise yields a strong low-temperature $(\pi,\pi)$ peak accompanied only by short-range $C_{\mathrm{stripe}}$ correlations down to $T/t=1/16$, while showing against DQMC at half filling and METTS under doping that free-trial CP-AFQMC suppresses $(\pi,\pi)$ correlations beyond nearest neighbors. We propose measuring $C_{\mathrm{stripe}}$ directly in spin-and-charge-resolved microscopes~\cite{koepsell2021,bourgund2025,chalopin2026} by replacing $\mathbf S_i\cdot\mathbf S_j$ with $3S_i^z S_j^z$ in Eqn.~\eqref{eq:B} and separating $r<4$ from $r\geq4$ to distinguish short-range polaronic domain walls from extended stripes without pinning fields. Thermal fPEPS can likewise benchmark polaron, string, and compressibility observables~\cite{chiu2019,koepsell2019,hartke2020,bohrdt2021,chalopin2026}, while gradient optimization and symmetry projection~\cite{mizusaki2004,tahara2008,liu2021,liu,wu2026tensormc} can extend single-layer fPEPS to finite $t'$~\cite{chalopin2025} and larger thermal clusters to study superconducting stripes, the pseudogap~\cite{simkovic2024}, and $d$-wave superconductivity.

\prlsection{Acknowledgments}
We thank Liang Fu, Patrick A. Lee, Joseph Tindall, Ashvin Vishwanath, Yantao Wu, Michael P. Zaletel, and Lu Zhang for helpful discussions. We also thank Zhehao Dai, Yantao Wu, and Michael P. Zaletel for earlier collaboration on fermionic tensor networks. T.W. acknowledges support from the Harvard Quantum Initiative Fellowship, the Simons Collaboration on Ultra-Quantum Matter through Simons Foundation Grant No.~651440, and the U.S. Department of Energy, Office of Science, Office of Basic Energy Sciences under Grant No.~DE-FG02-03ER46076. Computations were run on the FASRC Cannon cluster supported by the FAS Division of Science Research Computing Group at Harvard University, the Engaging cluster provided by the MIT Office of Research Computing and Data (ORCD), and the Lawrencium cluster provided by the IT Division at Lawrence Berkeley National Laboratory and supported by the U.S. Department of Energy, Office of Science, Office of Basic Energy Sciences under Contract No.~DE-AC02-05CH11231. We used AI models, specifically Anthropic Claude Fable~5.2 and OpenAI ChatGPT~6 Astra for developing the simulation code and Google Gemini for polishing the writing.

\bibliography{references}
\end{document}